\documentclass[11pt,a4paper]{article}

\usepackage[T1]{fontenc}
\usepackage[utf8]{inputenc}
\usepackage{lmodern}
\usepackage[a4paper,top=2.5cm,bottom=2.7cm,left=2.4cm,right=2.4cm,headheight=14pt]{geometry}
\usepackage{amsmath,amssymb,bm}
\usepackage{graphicx}
\usepackage{ifpdf}
\ifpdf\usepackage{epstopdf}\fi
\usepackage{booktabs,array}
\usepackage[dvipsnames]{xcolor}
\usepackage{authblk}
\usepackage[font=small,labelfont=bf,labelsep=period,width=0.94\textwidth]{caption}
\usepackage{titlesec}
\usepackage{fancyhdr}
\usepackage[numbers,sort&compress]{natbib}
\usepackage[colorlinks=true,linkcolor=NavyBlue,citecolor=NavyBlue,urlcolor=NavyBlue,
            pdftitle={Spinning charged particles on Poincare cones around magnetically charged black holes},
            pdfauthor={S. Gurtas Dogan, A. Guvendi}]{hyperref}

\renewcommand{\thesection}{\Roman{section}}
\renewcommand{\thesubsection}{\Alph{subsection}}
\makeatletter
\renewcommand{\p@subsection}{\thesection\,}
\makeatother
\titleformat{\section}{\normalfont\large\bfseries}{\thesection.}{0.6em}{}
\titleformat{\subsection}{\normalfont\normalsize\bfseries}{\thesubsection.}{0.6em}{}
\titleformat{\paragraph}[runin]{\normalfont\normalsize\itshape}{}{0pt}{}[.]
\titlespacing*{\paragraph}{0pt}{0.9ex plus .3ex minus .2ex}{0.6em}
\fancypagestyle{plain}{\fancyhf{}\fancyfoot[C]{\small\thepage}}

\newcommand{\cJ}{\mathcal{J}}
\newcommand{\cR}{\mathcal{R}}
\newcommand{\pc}{\mathfrak{p}}     % dimensionless coupling qP/(mu M)
\newcommand{\hs}{\mathsf{s}}
\newcommand{\dd}{\mathrm{d}}

\title{\bfseries Spinning charged particles on Poincar\'e cones\\[2pt] around magnetically charged black holes}
\author[1]{Semra Gurtas Dogan\thanks{E-mail: semragurtasdogan@hakkari.edu.tr (Corresponding Author)}}
\author[2]{Abdullah Guvendi\thanks{E-mail: abdullah.guvendi@erzurum.edu.tr}}
\affil[1]{Department of Medical Imaging Techniques, Hakkari University, 30000 Hakkari, T\"urkiye}
\affil[2]{Department of Basic Sciences, Erzurum Technical University, 25050 Erzurum, T\"urkiye}
\date{}

\begin{document}
\maketitle
\thispagestyle{plain}

\begin{abstract}
\noindent
We study an electrically charged spinning test body in a static, spherically symmetric spacetime with magnetic monopole flux, using the Mathisson--Papapetrou--Dixon--Souriau equations with the Tulczyjew condition. The radial projection of the conserved total angular momentum is $\mathbf n\cdot\mathbf J=S^{\hat\theta\hat\phi}-qP$, independently of the metric function, of the gyromagnetic coupling and of the spin expansion, so the opening of the Poincar\'e cone changes only through the radial spin. At linear order in spin, circular cone orbits have a stationary spin direction. For gyromagnetic ratio $g=2$ it is the cone normal, and the radial motion reduces to the equatorial motion of a neutral spinning particle with angular momentum $\sqrt{J^2-q^2P^2}$; the radial potential, the innermost stable circular orbit (ISCO) and the radial epicyclic frequency are then independent of $qP$, while the azimuthal frequency and the periapsis advance are not. For $g\neq2$ the stationary spin is tilted, the particle carries a hidden momentum, and the linear ISCO shift depends on charge and gyromagnetic ratio only through $\Lambda=(1-g/2)qP/(\mu M)$; for $\Lambda\gtrsim2$ an aligned spin moves the ISCO outward. Integrations of the full equations with two independent codes confirm these results, with residuals of order $s^2$. Finite-spin circular orbits of the full pole--dipole equations, found as relative equilibria, give the ISCO and reproduce the linear coefficients to four digits for $g=0,1,2,3$ and $|s|\le0.1\,\mu M$. For magnetic Reissner--Nordstr\"om and Bardeen black holes we give the ISCO, a Weierstrass solution of the bound $g=2$ orbits, the 3:2 frequency-ratio radii and the energies of several periodic orbits.
\end{abstract}

\noindent\textbf{Keywords:} spinning particles; Mathisson--Papapetrou--Dixon equations; magnetic monopole; regular black holes; Poincar\'e cone; gyromagnetic ratio

%=====================================================================
\section{Introduction}
%=====================================================================

At pole--dipole order an extended body in general relativity obeys the Mathisson--Papapetrou equations \cite{Mathisson,Papapetrou}, which Dixon placed on a covariant multipole footing \cite{Dixon64,Dixon70,Dixon74}. The electromagnetic moments enter through Dixon's charge-current analysis \cite{Dixon70II}, and the combined gravitational and electromagnetic system is that of Souriau and K\"unzle \cite{Souriau74,Kunzle72}; in the weak-field limit its spin precession is the Bargmann--Michel--Telegdi (BMT) law \cite{BMT}. A spin supplementary condition (SSC) fixes the representative worldline. We use the Tulczyjew condition \cite{Tulczyjew59}; the meaning of the common SSCs and the momentum--velocity relation are discussed in Refs.~\cite{CostaNatario15,EhlersRudolph77,KyrianSemerak07}.

Charged spinning test bodies were first studied in Kerr--Newman spacetime \cite{Hojman77} and in Reissner--Nordstr\"om (RN) spacetime \cite{BiniGemelliRuffini00,Bini05}. Later work includes a covariant Hamiltonian formulation \cite{dAmbrosi16}, the ISCO of charged spinning particles \cite{ZhangLiu19}, a revision of the electromagnetic MPDS system \cite{Andrzejewski25}, and applications to quantum-improved, hairy, black-bounce and Kerr--Newman backgrounds \cite{Ladino23,Rakhimova25,Jumaniyozov25Bounce,Davlataliev24}. In the magnetically charged case of Ref.~\cite{Ladino23} the particle is a magnetic dipole treated with a Hamilton--Jacobi equation. Charged particles in magnetic fields have mostly been studied for fields that are uniform at infinity \cite{Wald74,FrolovShoom10}, with spin included in Refs.~\cite{Oteev25,MagRN25,Kolos26}, and for split-monopole magnetospheres \cite{KhanChen23}. In these configurations the field is not that of a magnetic monopole, and the orbits do not have the cone structure studied here.

For an electric charge $q$ in the field of a monopole $P$ the conserved angular momentum contains the field term $-qP\,\mathbf n$, $\mathbf n=\mathbf r/r$ \cite{Poincare1896}. Its radial projection is $-qP$, so a spinless trajectory lies on a cone around $\mathbf J$. The construction has string-free classical formulations \cite{WuYang76,Littlejohn22}, and Dirac's argument quantises $qP$ \cite{Dirac31}. Spin was included in flat space by Goldhaber \cite{Goldhaber65}. There $\mathbf J=\mathbf r\times\mathbf p+\mathbf S-qP\,\mathbf n$ is conserved for any $g$, so $\mathbf n\cdot\mathbf J=\mathbf n\cdot\mathbf S-qP$, and $g=2$ is distinguished by a supersymmetry of the Pauli Hamiltonian \cite{DHokerVinet84,DeJonghe95} with a classical counterpart \cite{NgomeHvH10}. Around black holes, Grunau and Kagramanova solved the charged geodesics of magnetic RN spacetime with elliptic functions \cite{GrunauKagramanova11}. Russo showed that circular orbits of electric charges around a magnetic black hole are displaced from the equatorial plane \cite{Russo20}, Lim related cone trajectories to equatorial geodesics of a conical-defect geometry \cite{Lim22}, cone confinement was found for dilatonic \cite{DilatonCone24} and power-Maxwell Kiselev \cite{Dariescu24} black holes, and Li, Del Grosso and Kaplan characterised off-equatorial circular orbits \cite{OffEq25}. A closely related spinless problem was recently studied by Nakao et al.~\cite{Nakao26}, who showed that a charged particle in a monopole magnetic field around a static spherical black hole has the same radial equation as in the absence of the monopole field, while its angular trajectory is confined to a cone. Their result establishes the spinless radial--angular separation that underlies the present construction. Our analysis does not claim the monopole-induced cone or the spinless radial decoupling as new; it extends that setting to a Tulczyjew pole--dipole body and derives the exact spin-dependent angular-momentum projection, the gyromagnetic-ratio-dependent stationary spin direction, hidden momentum, and the associated first-order and finite-spin circular-orbit consequences. Magnetically charged spinning particles around a Bardeen black hole were analysed in Ref.~\cite{Jumaniyozov26}, with a different charge assignment and force law. Magnetically charged black holes arise in the Standard Model coupled to gravity \cite{Maldacena21}; regular examples follow from nonlinear electrodynamics (NED) \cite{Bardeen68,ABG00,Bronnikov01}.

For neutral spinning particles the leading-spin dynamics is well studied: in Kerr spacetime \cite{Semerak99,SuzukiMaeda98,Saijo98}, for the ISCO of Schwarzschild and Kerr \cite{Jefremov15}, analytically in general spherical spacetimes \cite{WitzanyPiovano24}, and in the RN exterior \cite{Ciou25}. Beyond linear order the motion is not integrable even in Schwarzschild spacetime \cite{SuzukiMaeda97,Zelenka20}. The 3:2 orbital--epicyclic ratio enters resonance models of high-frequency quasi-periodic oscillations (QPOs) \cite{AbramowiczKluzniak01}, which have been applied to spinning particles \cite{QPOSchw26} and to magnetically charged black holes \cite{Hazarika25}, and rational frequency ratios classify periodic bound orbits \cite{LevinPG08}.

We study an electrically charged spinning test body in a static spherical spacetime with flux $F=P\sin\theta\,\dd\theta\wedge\dd\phi$, with magnetic RN and Bardeen as examples. (i) The conserved $\mathbf J$ has the radial projection $S^{\hat\theta\hat\phi}-qP$ for any static spherical metric, any $g$ and any spin; this is the curved-spacetime MPDS realization of the established monopole angular-momentum identity, rather than a new flat-space conservation law. (ii) At linear order in spin, circular cone orbits admit a stationary spin direction. (iii) For $g=2$ it is the cone normal and the radial motion is that of the neutral equatorial problem \cite{Jefremov15,WitzanyPiovano24,Ciou25}; this combines Lim's spinless map \cite{Lim22} with the neutral spinning-particle results, without additional terms. (iv) For $g\neq2$ the spin tilts, a hidden momentum appears, and the first-order circular-orbit energy depends on $q$, $P$ and $g$ only through $\Lambda=(1-g/2)qP/(\mu M)$; this part has no spinless or neutral analogue. (v) Integrations of the full equations, including finite-spin relative equilibria of the full pole--dipole system, test (i)--(iv).

We use $G=c=1$, signature $(-,+,+,+)$ and $[\nabla_\gamma,\nabla_\delta]V^\alpha=R^\alpha{}_{\beta\gamma\delta}V^\beta$. $M$ is the black-hole mass, $\mu$ the bare particle mass (Sec.~\ref{sec:uprel}), hatted indices refer to the static orthonormal frame, and $\pc\equiv qP/(\mu M)$ denotes the dimensionless coupling. Codes, logs and intermediate algebra are in the Supplementary Material (SM).

%=====================================================================
\section{Magnetically charged black holes}\label{sec:bg}
%=====================================================================

We consider the exterior static region, $f(r)>0$, of
\begin{equation}\label{eq:metric}
\dd s^2=-f(r)\,\dd t^2+\frac{\dd r^2}{f(r)}+r^2\left(\dd\theta^2+\sin^2\theta\,\dd\phi^2\right),
\qquad F=P\sin\theta\,\dd\theta\wedge\dd\phi ,
\end{equation}
with $r$ the areal radius. $F$ is closed, and for a NED Lagrangian $\mathcal L(\mathcal F)$, $\mathcal F=F_{\mu\nu}F^{\mu\nu}$, the source-free equation $\dd\star(\mathcal L_{\mathcal F}F)=0$ holds identically for this purely magnetic ansatz, because $\star(\mathcal L_{\mathcal F}F)\propto\dd t\wedge\dd r$. The examples are
\begin{align}
\text{magnetic RN:}\qquad & f(r)=1-\frac{2M}{r}+\frac{P^2}{r^2}, \label{eq:RN}\\
\text{Bardeen:}\qquad & f(r)=1-\frac{2Mr^2}{(r^2+P^2)^{3/2}}. \label{eq:Bardeen}
\end{align}
We take $P\ge0$; for Bardeen, $P$ is the parameter of the nonlinear monopole \cite{ABG00}. A horizon exists for $P\le M$ (RN) and $P\le4M/(3\sqrt3)$ (Bardeen). The test charge couples through the Lorentz force $qF^\mu{}_\nu u^\nu$, so the NED model enters only through the metric; a magnetically charged test body would need a dual-field prescription \cite{Jumaniyozov26,Overcharge20}. The ansatz \eqref{eq:metric} does not cover every static spherical solution (the dilatonic geometry of Ref.~\cite{DilatonCone24} is an example); the projection of Sec.~\ref{sec:nJ} holds for a general static spherical metric, the explicit radial equations only for \eqref{eq:metric}.

In the static frame $e^{\hat t}=\sqrt f\,\dd t$, $e^{\hat r}=\dd r/\sqrt f$, $e^{\hat\theta}=r\,\dd\theta$, $e^{\hat\phi}=r\sin\theta\,\dd\phi$ the Riemann tensor has the components \cite{Poisson04}
\begin{equation}\label{eq:Riemann}
R_{\hat t\hat r\hat t\hat r}=\tfrac12 f'',\quad
R_{\hat t\hat A\hat t\hat A}=\frac{f'}{2r},\quad
R_{\hat r\hat A\hat r\hat A}=-\frac{f'}{2r},\quad
R_{\hat\theta\hat\phi\hat\theta\hat\phi}=\frac{1-f}{r^2},
\end{equation}
with $\hat A\in\{\hat\theta,\hat\phi\}$ and those related by symmetry, and the field has the single component $F_{\hat\theta\hat\phi}=B(r)\equiv P/r^2$.

%=====================================================================
\section{The MPDS system and the role of \texorpdfstring{$g=2$}{g=2}}\label{sec:mpds}
%=====================================================================

\subsection{Equations of motion}

The momentum $p^\mu$ and spin tensor $S^{\mu\nu}$ evolve along $x^\mu(\tau)$, with $u^\mu=\dd x^\mu/\dd\tau$ and $u\cdot u=-1$, according to \cite{Dixon70,Souriau74,Kunzle72}
\begin{align}
\frac{Dp^\mu}{\dd\tau}&=-\frac12R^\mu{}_{\nu\rho\sigma}u^\nu S^{\rho\sigma}+qF^\mu{}_\nu u^\nu+\frac\kappa2S^{\rho\sigma}\nabla^\mu F_{\rho\sigma}, \label{eq:MPDp}\\
\frac{DS^{\mu\nu}}{\dd\tau}&=p^\mu u^\nu-p^\nu u^\mu+\kappa\left(F^\mu{}_\rho S^{\rho\nu}+F^\nu{}_\rho S^{\mu\rho}\right), \label{eq:MPDS}
\end{align}
with the Tulczyjew condition \cite{Tulczyjew59}
\begin{equation}\label{eq:TD}
S^{\mu\nu}p_\nu=0 .
\end{equation}
The torque rotates $S$ with generator $\kappa F$, while at zeroth order in spin $p$ is rotated with generator $(q/\mu)F$. The two coincide for $\kappa=q/\mu$, i.e.\ for $g=2$ in the convention
\begin{equation}\label{eq:kappa}
\kappa=\frac{g\,q}{2\mu}.
\end{equation}
$\kappa=0$ ($g=0$) removes the dipole torque but keeps the Lorentz force. The spin magnitude $\hs^2=\frac12S_{\mu\nu}S^{\mu\nu}$ is conserved; the specific spin $s=\hs/\mu$ has dimensions of length, and $|s|/M\ll1$ is the expansion condition used below.

\subsection{The momentum--velocity relation}\label{sec:uprel}

Differentiating \eqref{eq:TD} and using \eqref{eq:MPDp}--\eqref{eq:MPDS} gives, without approximation (cf.\ Ref.~\cite{EhlersRudolph77} for the gravitational case),
\begin{equation}\label{eq:uprel}
m^2u^\mu+S^{\mu\nu}\!\left(-\tfrac12R_{\nu\lambda\alpha\beta}S^{\alpha\beta}+qF_{\nu\lambda}\right)\!u^\lambda
=-(u\cdot p)\,p^\mu-\kappa S^{\mu\rho}F_{\nu\rho}p^\nu-\frac\kappa2S^{\mu\nu}S^{\alpha\beta}\nabla_\nu F_{\alpha\beta},
\end{equation}
with $m^2=-p\cdot p$. The relation is linear in $u^\mu$ and its contraction with $p_\mu$ is an identity, so it determines $u^\mu$ up to one free parameter, which the normalisation $u\cdot u=-1$ fixes on the future-directed branch. At linear order in $S$ we may set $u^\lambda\to p^\lambda/m$ in the terms already proportional to $S$, and the terms linear in $F$ combine into
\begin{equation}\label{eq:uplin}
m^2u^\mu=m\,p^\mu+\Big(\kappa-\frac qm\Big)S^{\mu\rho}F_{\rho\nu}p^\nu+O(S^2).
\end{equation}
For $g\neq2$ the field produces a hidden momentum \cite{GrallaHarteWald10}, and $u$ and $p$ differ at $O(S)$; for $g=2$
\begin{equation}\label{eq:upg2}
u^\mu=\frac{p^\mu}{m}+O(S^2)\qquad(g=2).
\end{equation}
For $\kappa\neq0$ the dynamical mass $m=\sqrt{-p\cdot p}$ varies. To first order in spin $\dd m/\dd\tau=-\frac\kappa2u^\lambda\nabla_\lambda(S^{\rho\sigma}F_{\rho\sigma})$, so $m+\frac\kappa2S^{\rho\sigma}F_{\rho\sigma}$ is constant at this order; we call this constant the bare mass $\mu$. Since $S^{\rho\sigma}F_{\rho\sigma}=2B\,S^{\hat\theta\hat\phi}$,
\begin{equation}\label{eq:mass}
m=\mu-\kappa B\,S^{\hat\theta\hat\phi}+O(S^2),
\end{equation}
the rest energy shifted by the dipole energy of a magnetic moment $\kappa\hs$.

%=====================================================================
\section{Conserved quantities and the radial projection of \texorpdfstring{$\mathbf J$}{J}}\label{sec:cons}
%=====================================================================

\subsection{Gauge-invariant Killing constants}

Let $\xi$ be a Killing vector with $\mathcal L_\xi F=0$. Since $\dd F=0$, the 1-form $\iota_\xi F$ is closed, and on the exterior region it is exact, $\xi^\mu F_{\mu\nu}=-\partial_\nu\Phi_\xi$. For the rotations $\Phi_\xi$ is a global scalar built from $F$, free of the Dirac-string dependence of a monopole potential. The quantity
\begin{equation}\label{eq:Qxi}
Q_\xi=p_\mu\xi^\mu+\frac12S^{\mu\nu}\nabla_\mu\xi_\nu+q\,\Phi_\xi
\end{equation}
is conserved along every solution of \eqref{eq:MPDp}--\eqref{eq:MPDS}, without the Tulczyjew condition and without a spin expansion (Appendix~\ref{app:proof}). For $\partial_t$ and the three rotations $\xi_{(i)}$ one finds $\Phi_t=0$ and $\Phi_{(i)}=-P\,n_i$ with $\mathbf n=(\sin\theta\cos\phi,\sin\theta\sin\phi,\cos\theta)$. The energy $E=-Q_t$ and the total angular momentum $J_i=Q_{(i)}$ are
\begin{align}
E&=\sqrt f\,p^{\hat t}-\tfrac12f'\,S^{\hat t\hat r}, \label{eq:E}\\
\mathbf J&=r\,\mathbf n\times\mathbf p_\perp+S^{\hat\theta\hat\phi}\,\mathbf n+\sqrt f\left(S^{\hat\phi\hat r}\,\mathbf e_{\hat\theta}+S^{\hat r\hat\theta}\,\mathbf e_{\hat\phi}\right)-qP\,\mathbf n , \label{eq:J}
\end{align}
where $\mathbf p_\perp=p^{\hat\theta}\mathbf e_{\hat\theta}+p^{\hat\phi}\mathbf e_{\hat\phi}$ and $\mathbf e_{\hat\theta},\mathbf e_{\hat\phi}$ are unit vectors of $\mathbb R^3$. The radial part $S^{\hat\theta\hat\phi}$ of the static observer's spin vector enters undistorted, the transverse part with the redshift factor $\sqrt f$.

\subsection{The radial projection}\label{sec:nJ}

Contracting \eqref{eq:J} with $\mathbf n$ removes the orbital term and the transverse spin:
\begin{equation}\label{eq:nJ}
\mathbf n\cdot\mathbf J=S^{\hat\theta\hat\phi}-qP .
\end{equation}
The identity does not depend on $f$, on $\kappa$ or on the spin expansion. For a general line element $-A\,\dd t^2+B\,\dd r^2+C\,\dd\Omega^2$ only the coefficient of the transverse spin changes, and its contraction with $\mathbf n$ still vanishes. In flat space \eqref{eq:nJ} reduces to the relation quoted in Sec.~I. Since $\mathbf J$ is constant, the angle $\vartheta$ between $\mathbf n$ and $\mathbf J$ obeys
\begin{equation}\label{eq:coneangle}
\cos\vartheta(\tau)=\frac{S^{\hat\theta\hat\phi}(\tau)-qP}{|\mathbf J|},
\end{equation}
so the particle stays on a cone of fixed opening angle if and only if $S^{\hat\theta\hat\phi}$ is constant. Even for $q=0$ a constant nonzero radial spin gives a cone rather than a plane.

%=====================================================================
\section{Spin on the cone}\label{sec:cone}
%=====================================================================

We align $\mathbf J$ with the $z$ axis. The spinless cone is $\theta=\vartheta_0$ with $\cos\vartheta_0=-qP/|\mathbf J|$, and its normal is $\mathbf e_{\hat\theta}$.

\subsection{Transport of the spin vector}

At zeroth order in spin $Dp^\mu/\dd\tau=(q/\mu)F^\mu{}_\nu p^\nu$. For $g=2$ the spin tensor obeys the same law, so both are parallel with respect to $\widetilde D=D-(q/\mu)F$, with $F$ acting on each index. Because the Levi-Civita tensor is Lorentz invariant, the Pauli--Lubanski vector $s_\mu=-\frac1{2m}\epsilon_{\mu\nu\rho\sigma}p^\nu S^{\rho\sigma}$ obeys
\begin{equation}\label{eq:spintransport}
\frac{Ds^\mu}{\dd\tau}=\frac q\mu F^\mu{}_\nu s^\nu+O(S^2)\qquad(g=2).
\end{equation}
For $g\ne2$ spin and momentum rotate at different rates, which gives the anomalous (BMT) precession \cite{BMT}.

\subsection{The cone normal for \texorpdfstring{$g=2$}{g=2}}

Take a worldline on the cone, $u=u^{\hat t}e_{\hat t}+u^{\hat r}e_{\hat r}+u^{\hat\phi}e_{\hat\phi}$, and the spin $s=-\hs\,e_{\hat\theta}$ (aligned with the orbital angular momentum for $\hs>0$). The connection 1-forms of the static frame are
\begin{equation}\label{eq:connection}
\omega^{\hat t}{}_{\hat r}=\frac{f'}{2\sqrt f}e^{\hat t},\quad
\omega^{\hat\theta}{}_{\hat r}=\frac{\sqrt f}{r}e^{\hat\theta},\quad
\omega^{\hat\phi}{}_{\hat r}=\frac{\sqrt f}{r}e^{\hat\phi},\quad
\omega^{\hat\phi}{}_{\hat\theta}=\frac{\cot\theta}{r}e^{\hat\phi}.
\end{equation}
Because $u^{\hat\theta}=0$, only the $\hat\phi$ component of $Ds^{\hat a}/\dd\tau=\dd s^{\hat a}/\dd\tau+\omega^{\hat a}{}_{\hat b}(u)s^{\hat b}$ can differ from zero, and the right-hand side of \eqref{eq:spintransport} has only the component $-(q/\mu)B\,s^{\hat\theta}$ there. With $s^{\hat a}$ constant,
\begin{equation}\label{eq:statcond}
\frac{\cot\vartheta_0}{r}\,u^{\hat\phi}=-\frac{qP}{\mu r^2}.
\end{equation}
At zeroth order in spin $J_z=p_\phi-qP\cos\vartheta_0=|\mathbf J|$ and $|\mathbf J|\cos\vartheta_0=-qP$, so $p_\phi=|\mathbf J|\sin^2\vartheta_0$ and $r\mu u^{\hat\phi}=|\mathbf J|\sin\vartheta_0$ on \emph{any} cone orbit; \eqref{eq:statcond} is then the Poincar\'e relation itself. For $g=2$ an orbit on $\vartheta=\vartheta_0$ with spin along the cone normal therefore remains so at linear order, on circular and eccentric orbits alike. The Tulczyjew condition fixes
\begin{equation}\label{eq:Scomp}
S^{\hat r\hat\phi}=\hs\,u^{\hat t},\qquad S^{\hat t\hat r}=-\hs\,u^{\hat\phi},\qquad S^{\hat t\hat\phi}=\hs\,u^{\hat r},\qquad S^{\hat\theta\hat\phi}=S^{\hat t\hat\theta}=S^{\hat r\hat\theta}=0 ,
\end{equation}
so $S^{\rho\sigma}F_{\rho\sigma}=0$ and $m=\mu$ at this order.

\subsection{General \texorpdfstring{$g$}{g}: a tilted stationary spin}\label{sec:tilt}

For $g\neq2$ and $qP\neq0$ the cone normal is not stationary. On a circular cone orbit, $u^{\hat t}=\gamma$, $u^{\hat\phi}=\gamma v$, the rest-frame spin obeys $\dd\mathbf s/\dd\tau=\bm\Omega\times\mathbf s$ in the comoving triad $(e_{\hat r},e_{\hat\theta},e_{\hat\phi'})$, $e_{\hat\phi'}$ being the boosted azimuthal vector, with
\begin{equation}\label{eq:Omega}
\Omega_{\hat\theta}=\gamma^2v\left(\frac{\sqrt f}{r}-\frac{f'}{2\sqrt f}\right)\overset{v=v_0}{=}\frac{\sqrt f\,v_0}{r},\qquad
\Omega_{\hat r}=\left(1-\frac g2\right)\frac q\mu\,\gamma\frac{P}{r^2},\qquad \Omega_{\hat\phi'}=0 ,
\end{equation}
where $v_0^2=rf'/(2f)$ is the spinless circular velocity, so the second form of $\Omega_{\hat\theta}$ holds at zeroth order in spin. $\Omega_{\hat\theta}$ is the rotation of the comoving triad relative to the static tetrad; $\Omega_{\hat r}$ is the anomalous transport, since the two generators differ by $(g/2-1)q/\mu$ and the comoving field is $\gamma B$. The stationary spin points along $\bm\Omega$, tilted from the cone normal towards the radial direction by
\begin{equation}\label{eq:tilt}
\tan\beta=\frac{\Omega_{\hat r}}{\Omega_{\hat\theta}}=\left(1-\frac g2\right)\frac{\gamma\,qP}{\mu\,v\,r\sqrt f}
=-\left(1-\frac g2\right)\frac{\gamma^2}{\sqrt f}\cot\vartheta_0 ,
\end{equation}
using $\cot\vartheta_0=-qP/(\mu\gamma vr)$. For the reference orbit of Sec.~\ref{sec:num} ($P=0.5M$, $qP=\mu M$, $r=8M$, $g=0$), $\beta=0.374$ and $\gamma\sin\beta=0.398$. For $\mathbf s=-\hs(\cos\beta\,\mathbf e_{\hat\theta}+\sin\beta\,\mathbf e_{\hat r})$ the static-frame radial spin is $S^{\hat\theta\hat\phi}=-\gamma\hs\sin\beta$. It is constant, so by \eqref{eq:coneangle} the cone is rigid, with
\begin{equation}\label{eq:shiftedcone}
\cos\vartheta_0=-\frac{qP+\gamma\hs\sin\beta}{|\mathbf J|}.
\end{equation}
If the spin starts along the cone normal instead, it precesses about the stationary axis with frequency $|\bm\Omega|$, the radial spin oscillates between zero and $\gamma\hs|\sin2\beta|$, and \eqref{eq:coneangle} turns this into a nutation of the cone angle. For $qP=0$ the tilt vanishes for every $g$.

%=====================================================================
\section{Radial dynamics on the cone}\label{sec:corr}
%=====================================================================

Sections~\ref{sec:first}--\ref{sec:freq} treat $g=2$; Sec.~\ref{sec:gneq2} treats $g\neq2$.

\subsection{First integrals}\label{sec:first}

\begin{figure}[htbp]
\centering
\includegraphics[width=0.85\textwidth]{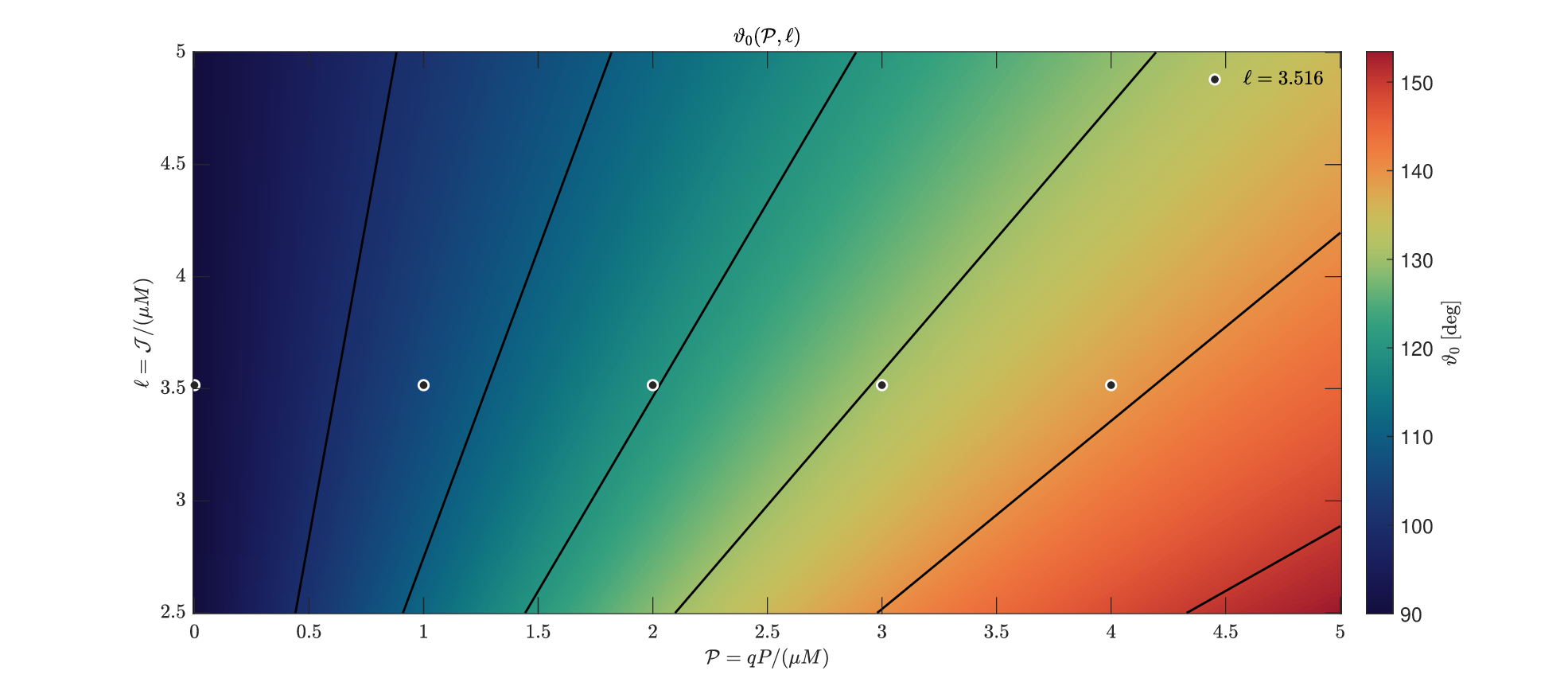}
\caption{Cone half-angle $\vartheta_0$ (degrees) from $\cos\vartheta_0=-\pc/\sqrt{\ell^2+\pc^2}$, Eq.~\eqref{eq:calJ}, as a function of $\pc=qP/(\mu M)$ and $\ell=\cJ/(\mu M)$; black contours mark $\vartheta_0=90^\circ,100^\circ,\dots,160^\circ$. Markers: $\ell=3.516$ at $\pc=0,1,2,3,4$, the orbits of Fig.~\ref{fig:orbits3d}.}
\label{fig:conemap}
\end{figure}

With \eqref{eq:upg2} and \eqref{eq:Scomp}, the constants \eqref{eq:E}--\eqref{eq:J} become
\begin{equation}\label{eq:Econe}
E=\mu\sqrt f\,u^{\hat t}+\tfrac12f'\,\hs\,u^{\hat\phi},\qquad
\mathbf J=-\left(r\mu u^{\hat\phi}+\sqrt f\,\hs\,u^{\hat t}\right)\mathbf e_{\hat\theta}-qP\,\mathbf n ,
\end{equation}
so $|\mathbf J|^2=\cJ^2+q^2P^2$ with
\begin{equation}\label{eq:calJ}
\cJ\equiv r\mu u^{\hat\phi}+\sqrt f\,\hs\,u^{\hat t}=\sqrt{|\mathbf J|^2-q^2P^2},
\qquad
\sin\vartheta_0=\frac{\cJ}{\sqrt{\cJ^2+q^2P^2}} .
\end{equation}
At linear order in spin these are the first integrals of a neutral spinning particle on an equatorial orbit \cite{Saijo98,WitzanyPiovano24}, with $\cJ$ as the angular momentum; $qP$ enters only through the relation between $\cJ$ and $|\mathbf J|$. Figure~\ref{fig:conemap} shows this relation: at fixed $\ell=\cJ/(\mu M)$ the cone opens as $\pc$ grows, while the reduced radial problem stays the same. The map is purely kinematic; its range $\ell\ge2.5$ includes values for which no circular orbit exists.

\subsection{Radial equation}\label{sec:radial}

With $\varepsilon=E/\mu$ and $\ell=\cJ/\mu$, solving \eqref{eq:Econe}--\eqref{eq:calJ} for $u^{\hat t},u^{\hat\phi}$ to first order in $s$ and imposing $u\cdot u=-1$ gives
\begin{equation}\label{eq:radial}
\left(\frac{\dd r}{\dd\tau}\right)^2=\cR(r)\equiv\varepsilon^2-f\left(1+\frac{\ell^2}{r^2}\right)-\frac{s\,\varepsilon\ell}{r}\left(f'-\frac{2f}{r}\right)+O(s^2),
\end{equation}
and the motion along the cone follows from
\begin{equation}\label{eq:psi}
\frac{\dd\psi}{\dd\tau}=\frac{u^{\hat\phi}}{r}=\frac{\ell-s\varepsilon}{r^2},\qquad
\psi\equiv\phi\,\sin\vartheta_0 ,
\end{equation}
with $\phi$ the azimuth about $\mathbf J$ and $\psi$ the angle on the unrolled cone. At this order $(r,\psi)$ obey the equations of an equatorial neutral spinning particle with energy $E$ and angular momentum $\cJ$. This is an order-by-order correspondence, not an equivalence of the full systems; for $s=0$ it is the conical-defect map of Lim \cite{Lim22}. For $g\ne2$ the radial spin and the hidden momentum spoil it.

\begin{figure}[htbp]
\centering
\includegraphics[width=\textwidth]{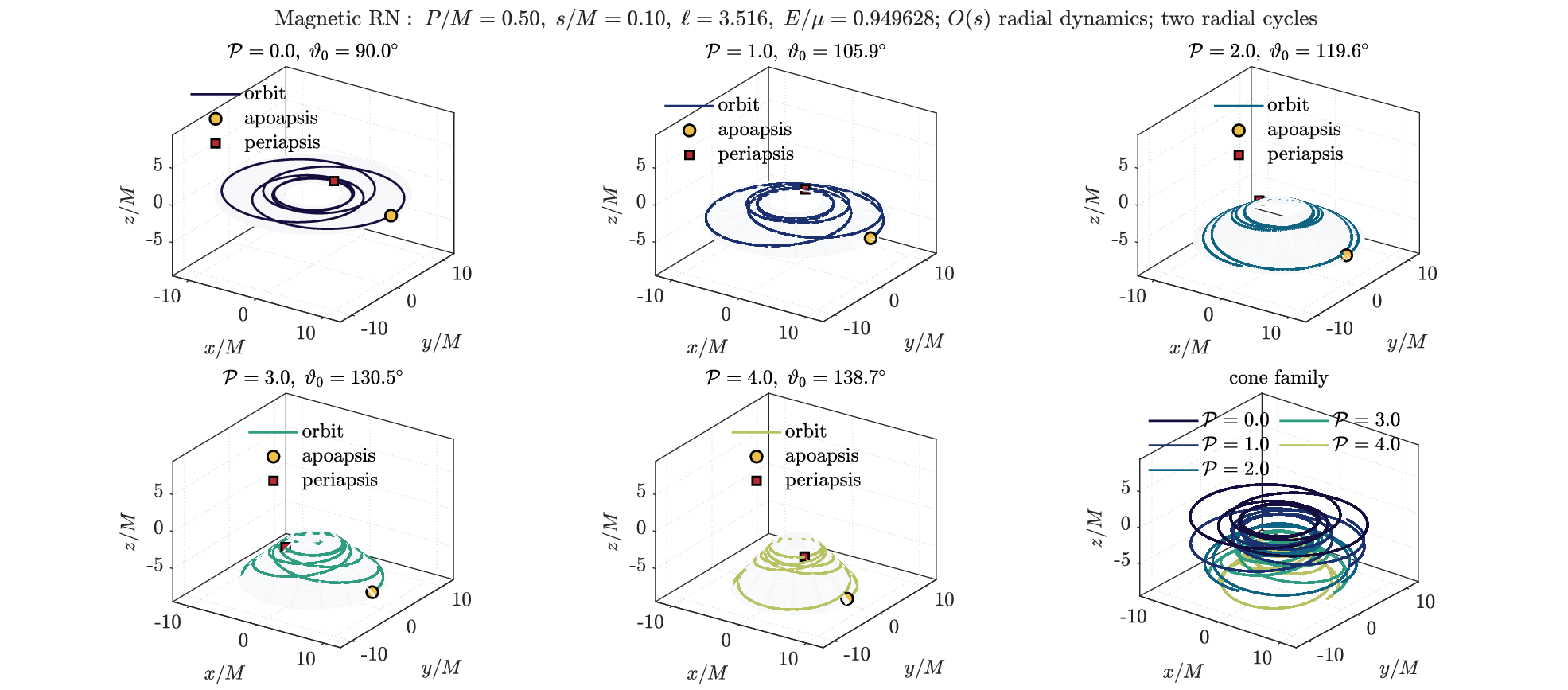}
\caption{Bound trajectories on Poincar\'e cones from Eqs.~\eqref{eq:radial}--\eqref{eq:psi}, embedded with Eq.~\eqref{eq:calJ}. The first five panels show $\pc=0,1,2,3,4$ (panel titles give $\vartheta_0$) on the corresponding cone; the last panel overlays all five. Circles mark apoapsis, squares periapsis. Magnetic RN, $M=\mu=1$, $P=0.5M$, $s=0.1M$, $g=2$, $\ell=3.516$, $E/\mu=0.949628$; two radial cycles. These are orbits of the first-order radial system; Sec.~\ref{sec:num} compares that system with the full equations.}
\label{fig:orbits3d}
\end{figure}

\begin{figure}[htbp]
\centering
\includegraphics[width=\textwidth]{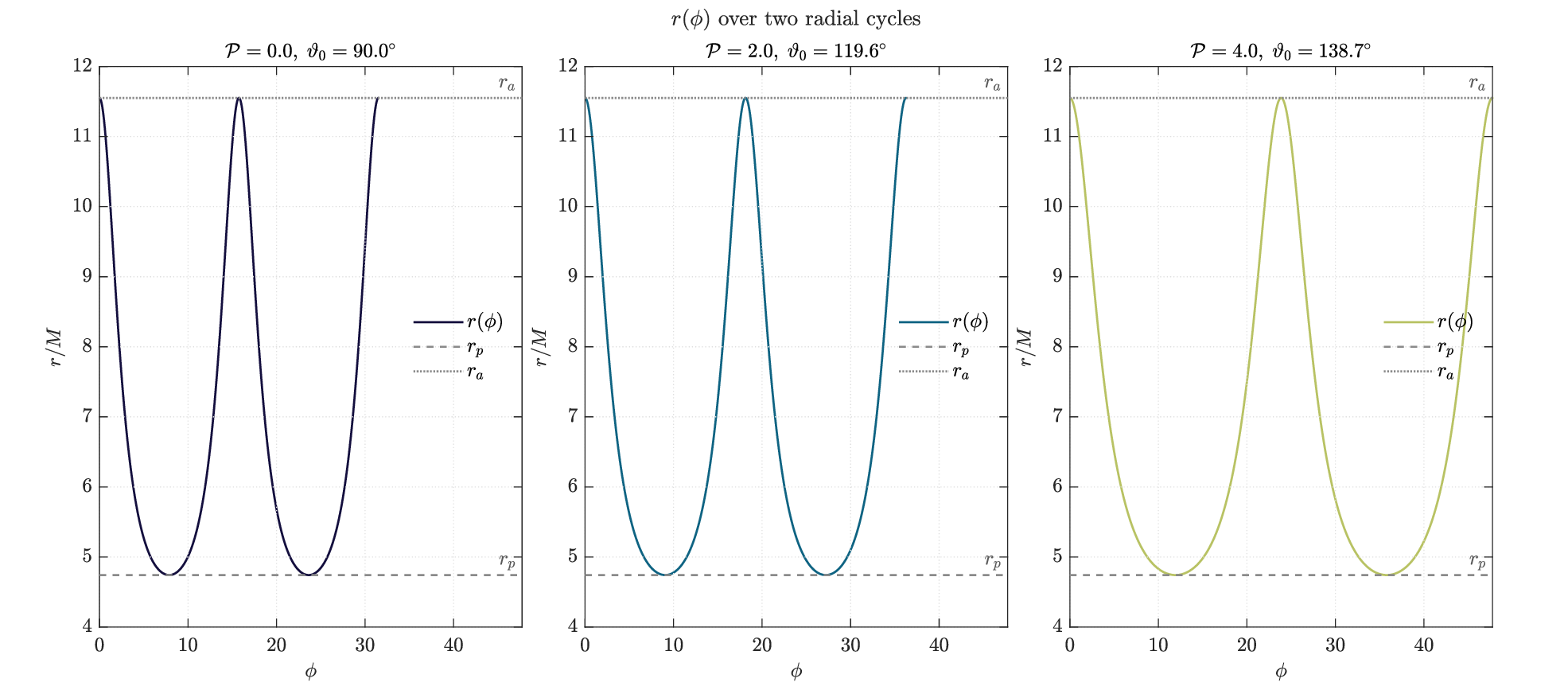}
\caption{ Radial history $r(\phi)$ over two radial cycles for the orbit of Fig.~\ref{fig:orbits3d}, for $\pc=0,2,4$ (left to right), on a common $\phi$ axis. Horizontal lines: periapsis and apoapsis, the exterior roots of $\cR(r)=0$. Increasing $\pc$ stretches the azimuthal interval and leaves $r_p$ and $r_a$ unchanged.}
\label{fig:rphi}
\end{figure}

\begin{figure}[htbp]
\centering
\includegraphics[width=0.85\textwidth]{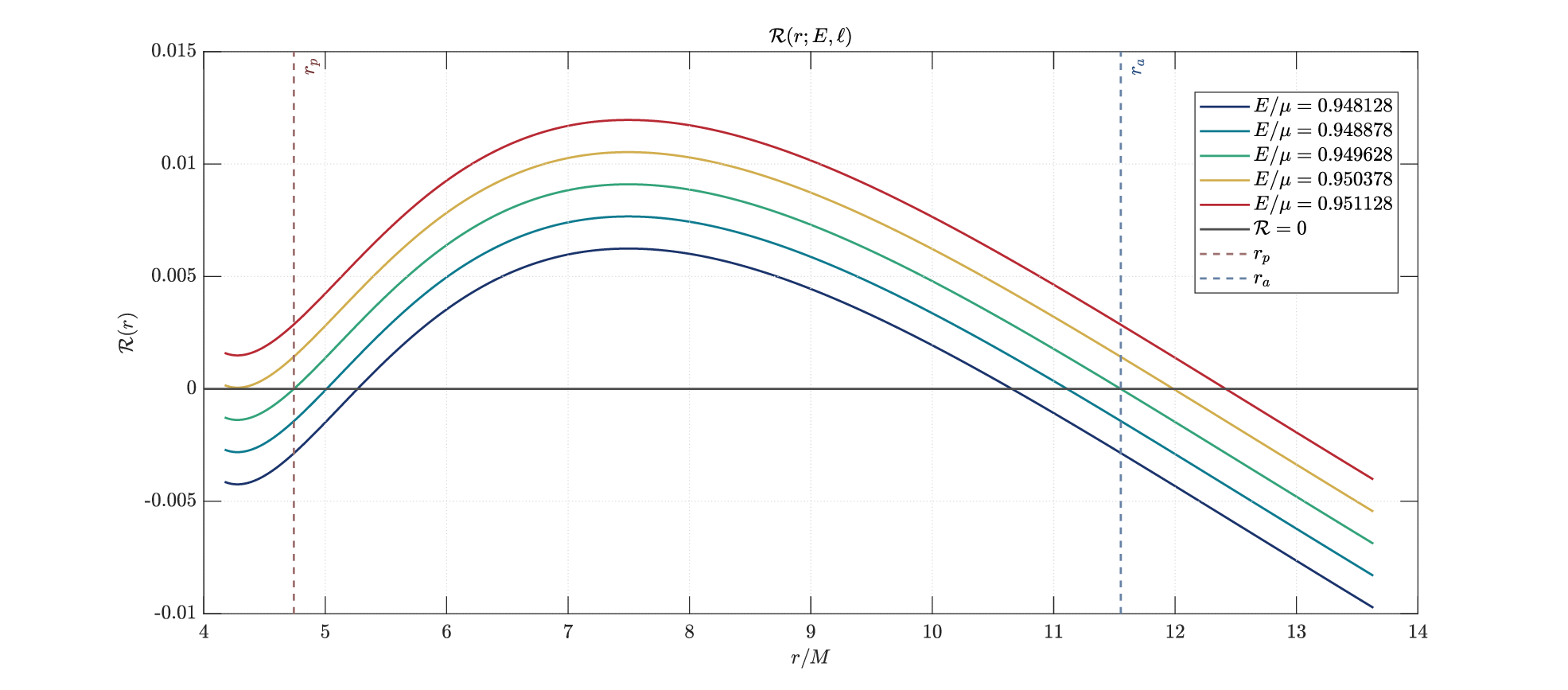}
\caption{Radial function $\cR(r)$ of Eq.~\eqref{eq:radial} for the parameters of Fig.~\ref{fig:orbits3d}, at $E/\mu=0.949628$ (central curve) and $E/\mu=0.949628+\delta E$ with $\delta E=\pm0.00075,\pm0.0015$. The motion is allowed where $\cR\ge0$; the vertical lines $r_p$ and $r_a$ refer to the central curve. The curve does not depend on $\pc$.}
\label{fig:Rfun}
\end{figure}

Figures~\ref{fig:orbits3d}--\ref{fig:Rfun} illustrate the reduction for one bound orbit. Because $\pc$ is absent from \eqref{eq:radial}, the radial motion and the turning points are the same for all $\pc$ (Fig.~\ref{fig:Rfun}); $\pc$ changes the embedding through $\phi=\psi/\sin\vartheta_0$, so the azimuth per radial cycle grows with $\pc$ (Figs.~\ref{fig:orbits3d} and \ref{fig:rphi}). The orbit has $r_p=4.741M$ and $r_a=11.552M$; its periapsis lies inside the ISCO ($r_{\rm ISCO}=5.445M$ at $s=0.1M$, Table~\ref{tab:isco}), and $\Delta\psi/2\pi=2.509$, a zoom--whirl orbit close to the periodic orbit $(z,w,v)=(2,1,1)$ of Table~\ref{tab:periodic}.

\subsection{Circular orbits and the ISCO}\label{sec:isco}

Write $u^{\hat t}=\gamma$, $u^{\hat\phi}=\gamma v$. Circular orbits follow from $\cR=\cR'=0$, or from the radial force balance:
\begin{equation}\label{eq:v}
v=v_0-s\,\frac{f'-rf''}{4\sqrt f}+O(s^2),\qquad
\varepsilon=\gamma\left(\sqrt f+\tfrac12f'vs\right),\qquad
\ell=\gamma\left(rv+\sqrt f\,s\right).
\end{equation}
The polar force balance involves the Lorentz force $qB\gamma v$ and the gyromagnetic force $-\kappa\gamma\hs\sqrt fP/r^3$ along $\mathbf e_{\hat\theta}$ and gives $\cot\vartheta_0=-[qP/(\mu\gamma vr)](1-\sqrt f\,s/vr)+O(s^2)$, in agreement with \eqref{eq:calJ}. With $\varepsilon(r)=\varepsilon_0(r)+s\,\varepsilon_1(r)$,
\begin{equation}\label{eq:eps01}
\varepsilon_0=\gamma_0\sqrt f,\qquad
\varepsilon_1=\gamma_0v_0\left[\frac{f'}{2}-\frac{\gamma_0^2}{4}\left(f'-rf''\right)\right],\qquad \gamma_0^2=\frac{2f}{2f-rf'} .
\end{equation}
The spinless ISCO $r_0$ is the minimum of $\varepsilon_0$, i.e.\ the outer root of $rff''+3ff'-2rf'^2=0$, which for magnetic RN is $Mr^3-6M^2r^2+9MP^2r-4P^4=0$ \cite{Pugliese11}. At linear order in spin it moves to
\begin{equation}\label{eq:iscoshift}
r_{\rm ISCO}=r_0-s\,\frac{\varepsilon_1'(r_0)}{\varepsilon_0''(r_0)}+O(s^2),
\end{equation}
which for Schwarzschild is $r_{\rm ISCO}=6M-2\sqrt{2/3}\,s$ \cite{Jefremov15}. Since \eqref{eq:radial} does not contain $qP$, the ISCO radius, energy and $\cJ$ are independent of $qP$ for $g=2$ at linear order; $qP$ enters through the cone angle and every quantity measured with $\phi$. Section~\ref{sec:num} shows that the $qP$ dependence at $O(s^2)$ is small.

\subsection{Frequencies and periodic orbits}\label{sec:freq}

In coordinate time the azimuthal frequency about $\mathbf J$ and the radial epicyclic frequency of a circular cone orbit are
\begin{equation}\label{eq:freq}
\Omega_\phi=\frac{\sqrt f\,v}{r\sin\vartheta_0},\qquad
\omega_r^2=-\frac{f}{2\gamma^2}\,\cR''(r),
\end{equation}
with $\cR''$ taken at fixed $\varepsilon$ and $\ell$. $\omega_r$ is the equatorial one, whereas $\Omega_\phi$ carries the factor $1/\sin\vartheta_0=\sqrt{1+q^2P^2/\cJ^2}$, as for $s=0$ \cite{OffEq25}. For bound orbits the azimuth about $\mathbf J$ per radial cycle and the rational number of the periodic-orbit taxonomy \cite{LevinPG08} are
\begin{equation}\label{eq:dphi}
\Delta\phi=\frac{\Delta\psi}{\sin\vartheta_0},\qquad
\Delta\psi=2\int_{r_p}^{r_a}\frac{\ell-s\varepsilon}{r^2\sqrt{\cR(r)}}\,\dd r ,\qquad
\tilde q=\frac{\Delta\phi}{2\pi}-1=w+\frac{v}{z} ,
\end{equation}
with zoom $z$, whirl $w$ and vertex number $v$ ($0\le v<z$, coprime). In the Newtonian limit $\Delta\psi\to2\pi$ and $\tilde q\to1/\sin\vartheta_0-1$, which is positive for $qP\neq0$: the monopole shifts the whole sequence of periodic orbits.

\paragraph{Analytic orbits for magnetic RN}
With $u=1/r$ and $x=\psi/(\ell-s\varepsilon)$, Eqs.~\eqref{eq:radial}--\eqref{eq:psi} give $(\dd u/\dd x)^2=\tilde Q(u)$ with the quartic ($M=1$)
\begin{equation}\label{eq:quartic}
\tilde Q(u)=(\varepsilon^2-1)+2u-\left(P^2+\ell^2-2s\varepsilon\ell\right)u^2+\left(2\ell^2-6s\varepsilon\ell\right)u^3-P^2\left(\ell^2-4s\varepsilon\ell\right)u^4 .
\end{equation}
Writing $\tilde Q=a_0u^4+4a_1u^3+6a_2u^2+4a_3u+a_4$, the Weierstrass invariants are $g_2=a_0a_4-4a_1a_3+3a_2^2$ and $g_3=a_0a_2a_4+2a_1a_2a_3-a_2^3-a_0a_3^2-a_1^2a_4$. A bound orbit oscillates between adjacent roots $u_a<u_p$ of $\tilde Q$, and from periapsis \cite{WhittakerWatson,HackmannLaemmerzahl08}
\begin{equation}\label{eq:wp}
u(\psi)=u_p+\frac{\tilde Q'(u_p)}{4\wp\!\left(\dfrac{\psi}{\ell-s\varepsilon};g_2,g_3\right)-\tfrac16\tilde Q''(u_p)},\qquad
\Delta\phi=\frac{2\omega_1(\ell-s\varepsilon)}{\sin\vartheta_0},
\end{equation}
where $\omega_1=K(m)/\sqrt{e_1-e_3}$ is the real half-period of $\wp$, $m=(e_2-e_3)/(e_1-e_3)$, and $e_1>e_2>e_3$ are the real roots of $4t^3-g_2t-g_3$ (the case $g_2^3-27g_3^2>0$). For $s=0$, \eqref{eq:wp} reduces to the solution of Ref.~\cite{GrunauKagramanova11}. For the orbit of Fig.~\ref{fig:orbits3d}, $2\omega_1(\ell-s\varepsilon)$ agrees with the quadrature in \eqref{eq:dphi} to $10^{-10}$, and for the eccentric orbit of Sec.~\ref{sec:num} with $s=0.05M$ to $6\times10^{-11}$ (SM). For Bardeen $r^4\cR$ is not a polynomial and \eqref{eq:dphi} is evaluated numerically.

\subsection{Circular orbits and the ISCO for \texorpdfstring{$g\neq2$}{g≠2}}\label{sec:gneq2}

We take $u=\gamma(e_{\hat t}+v\,e_{\hat\phi})$ with the spin along the stationary axis of Sec.~\ref{sec:tilt}. In this subsection $\mu=M=1$, so $\kappa=gq/2$ and $s=\hs$, and we keep first order in $s$. $v$ is the velocity of $u$; because of the hidden momentum, $p$ moves with a different velocity at $O(s)$.

\paragraph{Spin tensor, hidden momentum and mass}
The normal spin component gives \eqref{eq:Scomp} times $\cos\beta$, and the radial component adds $S^{\hat\theta\hat\phi}=-\gamma\hs\sin\beta$ and $S^{\hat t\hat\theta}=\gamma v\,\hs\sin\beta$. The only nonzero component of $F_{\rho\nu}p^\nu$ is $F_{\hat\theta\hat\phi}p^{\hat\phi}=B\gamma v$, so by \eqref{eq:uplin}
\begin{equation}\label{eq:hidden}
u^{\hat a}-\frac{p^{\hat a}}{m}=(\kappa-q)\,B\,\gamma^2v\,\hs\sin\beta\,(v,0,0,1),
\end{equation}
which is orthogonal to $u$, and by \eqref{eq:mass} $m=1+\kappa B\gamma\hs\sin\beta$.

\paragraph{Force balance and energy}
For a circular orbit $Dp^{\hat r}/\dd\tau=\omega^{\hat r}{}_{\hat t}(u)p^{\hat t}+\omega^{\hat r}{}_{\hat\phi}(u)p^{\hat\phi}$. The Lorentz force has no radial part; the spin--curvature force contributes $\gamma^2v\hs\cos\beta\,(f'-rf'')/2r$ and the dipole force $2\kappa\gamma\hs\sin\beta\,\sqrt fP/r^3$. The balance and \eqref{eq:E} give
\begin{align}
v&=v_0-s\cos\beta\,\frac{f'-rf''}{4\sqrt f}-s\sin\beta\,\frac{P}{2\gamma_0v_0r^2}\Big[2\kappa-v_0^2(\kappa-q)\Big], \label{eq:vgen}\\
\varepsilon&=\gamma\sqrt f+\tfrac12f'\gamma v\,s\cos\beta+s\sin\beta\,\sqrt f\,\gamma^2\frac{P}{r^2}\Big[\kappa-(\kappa-q)v^2\Big]. \label{eq:Egen}
\end{align}
Expanding $\gamma$ with \eqref{eq:vgen}, the terms proportional to $\kappa P$ cancel, and with \eqref{eq:tilt} the first-order energy is
\begin{equation}\label{eq:eps1gen}
\varepsilon_1(r)=\cos\beta\left[\varepsilon_1^{(g=2)}(r)+\frac{\gamma_0^3v_0\,\Lambda^2}{2r^3}\right],\qquad
\cos\beta=\left(1+\frac{2\Lambda^2\gamma_0^2}{r^3f'}\right)^{-1/2},\qquad
\Lambda\equiv\Big(1-\frac g2\Big)qP ,
\end{equation}
where $\varepsilon_1^{(g=2)}$ is the coefficient \eqref{eq:eps01}. Charge and gyromagnetic ratio therefore enter only through $\Lambda=(1-g/2)qP/(\mu M)$, and only through $\Lambda^2$: $g=2+\delta$ and $g=2-\delta$ give the same energy at equal $qP$. Different $(q,g)$ with the same $\Lambda$ have different velocities \eqref{eq:vgen} but the same $\varepsilon_1$; Sec.~\ref{sec:num} checks this against the full equations.

\begin{figure}[htbp]
\centering
\includegraphics[width=\textwidth]{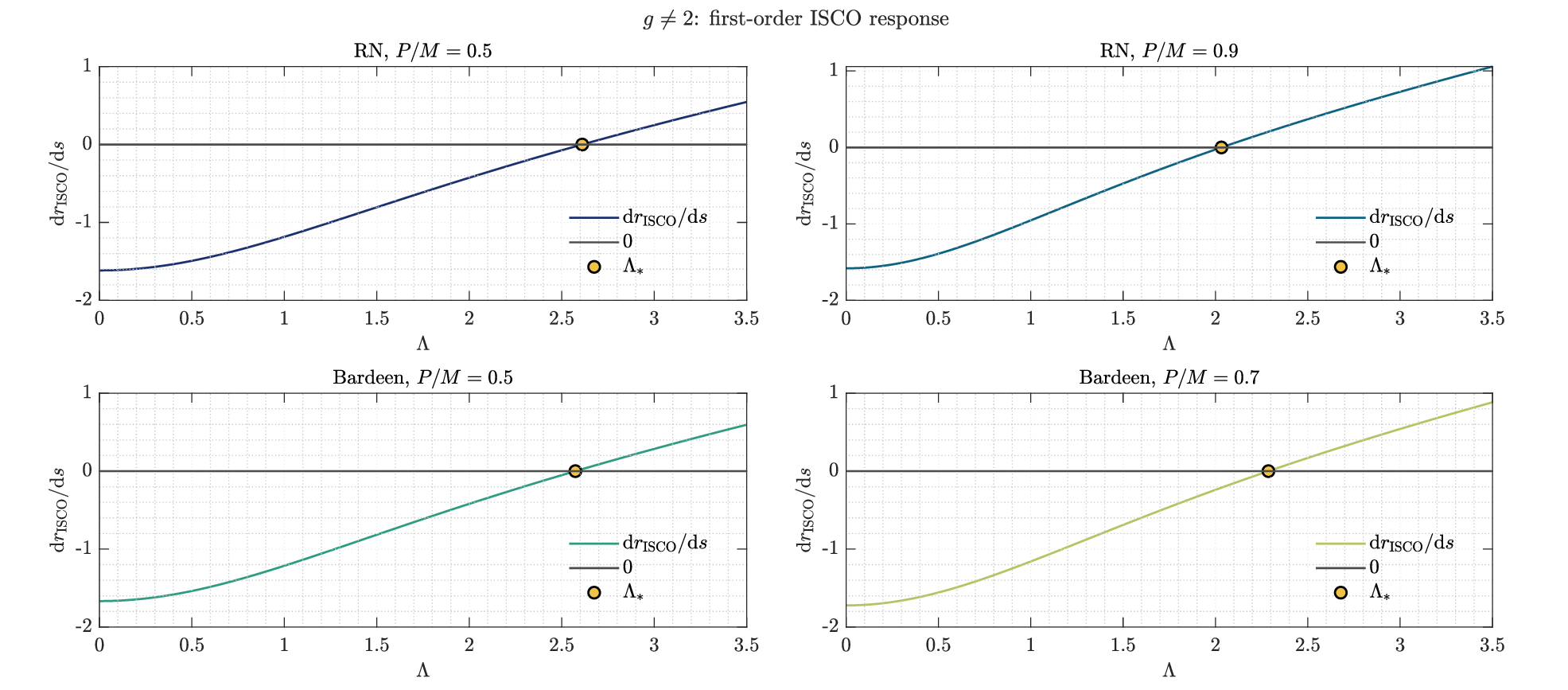}
\caption{First-order ISCO coefficient $\dd r_{\rm ISCO}/\dd s$ against $\Lambda=(1-g/2)qP/(\mu M)$, Eqs.~\eqref{eq:iscoshift} and \eqref{eq:eps1gen}. Top row: magnetic RN with $P/M=0.5$ and $0.9$; bottom row: Bardeen with $P/M=0.5$ and $0.7$. The horizontal line marks zero, and the circles mark the crossings $\Lambda_*$ of Table~\ref{tab:lstar}.}
\label{fig:iscog}
\end{figure}

\paragraph{ISCO shift}
The ISCO shift is again \eqref{eq:iscoshift}, now with \eqref{eq:eps1gen}; $\Lambda=0$ recovers Sec.~\ref{sec:isco}. Two effects reduce the inward shift caused by an aligned spin: the tilt lowers the normal spin component, which carries the spin--orbit coupling, by $\cos\beta$, and the radial spin and hidden momentum add the positive term $\propto\Lambda^2$. Figure~\ref{fig:iscog} shows the coefficient for four backgrounds. It increases monotonically with $\Lambda$ over $0\le\Lambda\le3.5$ and changes sign at the values $\Lambda_*$ of Table~\ref{tab:lstar}; for $\Lambda>\Lambda_*$ an aligned spin moves the ISCO outward at linear order. These are zeros of a first-order coefficient. The finite-spin ISCO of Sec.~\ref{sec:num} shows that the $O(s^2)$ terms stay small up to $\Lambda=2$ for $|s|\le0.1M$, so for $\Lambda$ near $\Lambda_*$ the sign of the total shift is set by the $s^2$ term. A small $|1-g/2|$ does not make $\Lambda$ small if $qP/(\mu M)$ is large.

\begin{table}[htbp]
\centering
\small
\begin{tabular}{lccc}
\toprule
Background & $P/M$ & $\dd r_{\rm ISCO}/\dd s$ at $\Lambda=0$ & $\Lambda_*$\\
\midrule
Magnetic RN & 0.5 & $-1.615602$ & 2.610922\\
Magnetic RN & 0.9 & $-1.580999$ & 2.032488\\
Bardeen     & 0.5 & $-1.667518$ & 2.573829\\
Bardeen     & 0.7 & $-1.722936$ & 2.286984\\
\bottomrule
\end{tabular}
\caption{Zero $\Lambda_*$ of the first-order ISCO coefficient $\dd r_{\rm ISCO}/\dd s=-\varepsilon_1'(r_0)/\varepsilon_0''(r_0)$ with Eq.~\eqref{eq:eps1gen}, obtained by bracketing and refining the positive root.}
\label{tab:lstar}
\end{table}

%=====================================================================
\section{Comparison with the full equations}\label{sec:num}
%=====================================================================

The full system \eqref{eq:MPDp}--\eqref{eq:TD} was integrated in coordinate components with two independent codes, a Mathematica notebook (explicit Runge--Kutta, \texttt{DifferenceOrder} 8) and a Python code (DOP853, relative tolerance $10^{-11}$). Both solve \eqref{eq:uprel} at each step as a linear system for $u$ and fix its normalisation on the future-directed branch; the spin tensor is built from a rest-frame spin vector, so that \eqref{eq:TD} holds exactly at $\tau=0$. The two codes agree to $3.4\times10^{-10}$ degrees in the cone angle over $\tau\le1500M$. Unless stated otherwise $M=\mu=1$, magnetic RN with $P=0.5$, $q=2$ ($qP=1$) and $r_0=8M$.

\paragraph{Exact relations}
Over $\tau=3000M$ (runs with $g=2,1,0$ and $s=0.05M$) the relative drift of $E$ stays below $3\times10^{-15}$, that of $\mathbf J$ below $3\times10^{-13}$, the Tulczyjew residual $\max|S^{\hat\mu\hat\nu}p_{\hat\nu}|/(\hs m)$ below $1.5\times10^{-11}$, and the drift of $\hs^2$ below $2\times10^{-10}$. The identity \eqref{eq:nJ} holds pointwise to rounding error, also when $S^{\hat\theta\hat\phi}$ oscillates.

\paragraph{Circular cone orbits and nutation}
Table~\ref{tab:scaling} lists the largest radial excursion and the spread of $\cos\vartheta$ over $\tau\le2500M$. For $g=2$ with the spin along the normal and initial data from \eqref{eq:calJ} and \eqref{eq:v}, both scale as $s^2$, as the linear-order construction requires. For $\kappa=0$ with the spin along the normal they scale as $s$: the spin precesses about the tilted axis \eqref{eq:tilt}, and radius and cone angle oscillate. At $s=0.05M$ the largest change of the cone angle is $9.5\times10^{-3}$ degrees for $g=2$, $0.334$ degrees for $g=1$ and $0.607$ degrees for $g=0$. For $\kappa=0$ with the spin along the stationary axis and the velocity from \eqref{eq:vgen} ($v-v_0=-0.0251\,s$), the residuals are again of order $s^2$, and $S^{\hat\theta\hat\phi}/\hs$ approaches $-\gamma\sin\beta=-0.398$ as $s\to0$. For $g=0,1,3$ the energies \eqref{eq:Egen} and $\varepsilon_0+s\varepsilon_1$ agree with the Killing energy of the full data to $O(s^2)$ (SM).

\begin{table}[htbp]
\centering
\small
\begin{tabular}{c ccc ccc}
\toprule
 & \multicolumn{2}{c}{$g=2$, normal spin} & \multicolumn{2}{c}{$\kappa=0$, normal spin} & \multicolumn{2}{c}{$\kappa=0$, stationary axis}\\
\cmidrule(lr){2-3}\cmidrule(lr){4-5}\cmidrule(lr){6-7}
$s/M$ & $\max|r-r_0|/M$ & $\Delta\cos\vartheta$ & $\max|r-r_0|/M$ & $\Delta\cos\vartheta$ & $\max|r-r_0|/M$ & $S^{\hat\theta\hat\phi}/\hs$\\
\midrule
0.1   & $4.96\times10^{-4}$ & $6.42\times10^{-4}$ & $1.04\times10^{-1}$ & $2.04\times10^{-2}$ & $1.99\times10^{-3}$ & $-0.405$\\
0.05  & $1.36\times10^{-4}$ & $1.60\times10^{-4}$ & $5.10\times10^{-2}$ & $1.02\times10^{-2}$ & $4.84\times10^{-4}$ & $-0.402$\\
0.025 & $3.56\times10^{-5}$ & $3.99\times10^{-5}$ & $2.53\times10^{-2}$ & $5.09\times10^{-3}$ & $1.19\times10^{-4}$ & $-0.400$\\
\bottomrule
\end{tabular}
\caption{Full-MPDS integrations of circular cone orbits (magnetic RN, $P=0.5M$, $qP=\mu M$, $r_0=8M$, $\tau\le2500M$). $\Delta\cos\vartheta$ is the spread of $\mathbf n\cdot\mathbf J/|\mathbf J|$; the last column is the time average of the static-frame radial spin.}
\label{tab:scaling}
\end{table}

\paragraph{Eccentric orbits}
Starting at $r=12M$ with zero radial velocity, an azimuthal velocity $1.08$ times the circular value and $g=2$, we integrated the full equations for $\tau\le6000M$ and $s=0.1,0.05,0.025,0$. The turning points predicted by \eqref{eq:radial} with the Killing constants of the initial data differ from the extrema of $r(\tau)$ by $2.0\times10^{-2}M$, $5.0\times10^{-3}M$ and $1.2\times10^{-3}M$, the same for $qP=\mu M$ and $2\mu M$, as \eqref{eq:radial} requires. The azimuth per radial cycle \eqref{eq:dphi} differs from the measured one by $2.5\times10^{-3}$, $6.3\times10^{-4}$ and $1.3\times10^{-4}$ rad for $qP=\mu M$ and by $2.5\times10^{-3}$, $6.4\times10^{-4}$ and $1.4\times10^{-4}$ rad for $qP=2\mu M$. Both differences scale as $s^2$ and vanish for $s=0$.

\paragraph{ISCO at finite spin}
Because metric and field are invariant under rotations, a circular cone orbit of the full system is a relative equilibrium: its phase-space velocity is a time translation combined with a rigid rotation about $\mathbf J$. With $\xi$ the rotational Killing vector about $\mathbf J/|\mathbf J|$ and $\omega$ the angular velocity,
\begin{equation}\label{eq:releq}
\frac{\dd x^\mu}{\dd\tau}=u^t\delta^\mu_t+\omega\,\xi^\mu,\qquad
\frac{\dd p^\mu}{\dd\tau}=\omega\,\partial_\nu\xi^\mu\,p^\nu,\qquad
\frac{\dd S^{\mu\nu}}{\dd\tau}=\omega\big(\partial_\alpha\xi^\mu S^{\alpha\nu}+\partial_\alpha\xi^\nu S^{\mu\alpha}\big),
\end{equation}
where the left-hand sides are the right-hand sides of \eqref{eq:MPDp}--\eqref{eq:MPDS} in coordinate components. We place the particle at $\theta=\pi/2$, $\phi=0$ and fix the remaining rotation about $\mathbf n$ by $p^{\hat\theta}=0$. The unknowns are the two static-frame velocity components of $p$, two angles of the spin vector and $\omega$; $\hs$ is fixed, and $m$ follows from $\mu=m+\frac\kappa2S^{\alpha\beta}F_{\alpha\beta}$, which reduces to \eqref{eq:mass} at linear order and along full trajectories with $s=0.1M$ varies by at most $2\times10^{-10}$ while $m$ varies by up to $3.5\times10^{-3}$. A Levenberg--Marquardt solve brings all components of \eqref{eq:releq} below $3\times10^{-15}$, and integrating the solutions over $\tau\le2000M$ keeps $|r-r_0|<2.1\times10^{-11}M$. Along a family of relative equilibria at fixed $\hs$ and $\mu$ one has $\dd E=\omega\,\dd|\mathbf J|$, so $E$ and $|\mathbf J|$ are extremal at the same radius, where the family changes stability. We take the ISCO as the minimum of $E(r)$; locating it from the minimum of $|\mathbf J|$ instead changes $r_{\rm ISCO}$ by at most $1.1\times10^{-7}M$ for $g=0$ and $g=2$ at $s=\pm0.025M$.

Table~\ref{tab:iscofull} gives the result for magnetic RN with $P=0.5M$, whose spinless ISCO is $r_0=5.6066M$ for every $qP$. The linear coefficients agree with \eqref{eq:eps1gen} to $3\times10^{-4}$ in all eight cases, and the three cases with $\Lambda^2=0.25$ ($g=0,1,3$) have the same coefficient, as \eqref{eq:eps1gen} requires; their $s^2$ coefficients differ, so beyond linear order $g$ and $qP$ no longer enter only through $\Lambda$. For $g=2$ the ISCO at $s=0.1M$ changes by $1.4\times10^{-4}M$ between $qP=0$ and $2\mu M$. The $s^2$ coefficients are below $0.5\,M^{-1}$ in magnitude, so for $|s|\le0.1\,\mu M$ the linear formula gives $r_{\rm ISCO}$ to within $5\times10^{-3}M$.

\begin{table}[htbp]
\centering
\small
\begin{tabular}{cccccccc}
\toprule
$g$ & $\pc$ & $\Lambda$ & \multicolumn{2}{c}{$\dd r_{\rm ISCO}/\dd s$} & $c_2$ & \multicolumn{2}{c}{$r_{\rm ISCO}/M$ at $s=0.1M$}\\
\cmidrule(lr){4-5}\cmidrule(lr){7-8}
 & & & Eq.~\eqref{eq:eps1gen} & full & & full & linear\\
\midrule
2 & 0   & 0     & $-1.6156$ & $-1.6157$ & $-0.40$ & 5.4409 & 5.4451\\
2 & 1   & 0     & $-1.6156$ & $-1.6157$ & $-0.40$ & 5.4410 & 5.4451\\
2 & 2   & 0     & $-1.6156$ & $-1.6156$ & $-0.40$ & 5.4411 & 5.4451\\
0 & 0.5 & 0.5   & $-1.4925$ & $-1.4924$ & $-0.19$ & 5.4557 & 5.4574\\
1 & 1   & 0.5   & $-1.4925$ & $-1.4924$ & $-0.25$ & 5.4550 & 5.4574\\
3 & 1   & $-0.5$& $-1.4925$ & $-1.4923$ & $-0.04$ & 5.4574 & 5.4574\\
0 & 1   & 1     & $-1.1850$ & $-1.1847$ & $+0.19$ & 5.4905 & 5.4881\\
0 & 2   & 2     & $-0.4263$ & $-0.4262$ & $+0.47$ & 5.5688 & 5.5640\\
\bottomrule
\end{tabular}
\caption{ISCO of the full MPDS equations at finite spin (magnetic RN, $P=0.5M$), from the exact circular orbits \eqref{eq:releq}. ``Full'' is $[r_{\rm ISCO}(s)-r_{\rm ISCO}(-s)]/2s$ and $c_2=[r_{\rm ISCO}(s)+r_{\rm ISCO}(-s)-2r_0]/2s^2$ (in $M^{-1}$), both at $s=0.025M$; at $s=0.05M$ and $0.1M$, $c_2$ changes by less than $0.003$. The last column is $r_0+s\,\dd r_{\rm ISCO}/\dd s$.}
\label{tab:iscofull}
\end{table}

%=====================================================================
\section{Observables for magnetic RN and Bardeen black holes}\label{sec:obs}
%=====================================================================

The results of this section are for $g=2$ at linear order in $s$; the full-equation tests of Sec.~\ref{sec:num} bound the $O(s^2)$ terms. Numerical procedures are summarised in Appendix~\ref{app:num}.

\subsection{ISCO}

Table~\ref{tab:isco} gives the spinless ISCO and the linear spin coefficient, which are independent of $qP$. Aligned spin moves the ISCO inward in both geometries, but $|\dd r_{\rm ISCO}/\dd s|$ decreases with $P$ in RN and increases in Bardeen, so at equal $P$ the spin correction distinguishes the two solutions even where their spinless ISCO radii are close ($5.420M$ and $5.358M$ at $P=0.6M$).

\begin{table}[htbp]
\centering
\small
\begin{tabular}{lccccc}
\toprule
Background & $P/M$ & $r_0/M$ & $E_0/\mu$ & $\ell_0$ & $\dd r_{\rm ISCO}/\dd s$\\
\midrule
RN      & 0.0 & 6.000000 & 0.942809 & 3.464102 & $-1.632993$\\
RN      & 0.3 & 5.862783 & 0.941587 & 3.420061 & $-1.626814$\\
RN      & 0.5 & 5.606643 & 0.939166 & 3.337737 & $-1.615602$\\
RN      & 0.6 & 5.419845 & 0.937278 & 3.277653 & $-1.607809$\\
RN      & 0.9 & 4.513745 & 0.926342 & 2.987864 & $-1.580999$\\
Bardeen & 0.2 & 5.935950 & 0.942275 & 3.450475 & $-1.637655$\\
Bardeen & 0.4 & 5.734342 & 0.940536 & 3.407562 & $-1.653410$\\
Bardeen & 0.5 & 5.572225 & 0.939070 & 3.373074 & $-1.667518$\\
Bardeen & 0.6 & 5.358128 & 0.937040 & 3.327644 & $-1.688706$\\
Bardeen & 0.7 & 5.075051 & 0.934184 & 3.268013 & $-1.722936$\\
\bottomrule
\end{tabular}
\caption{Spinless ISCO radius $r_0$, energy $E_0$ and angular momentum $\ell_0=\cJ_0/(\mu M)$, and the linear spin coefficient $-\varepsilon_1'(r_0)/\varepsilon_0''(r_0)$ for $g=2$; $r_{\rm ISCO}=r_0+s\,\dd r_{\rm ISCO}/\dd s+O(s^2)$.}
\label{tab:isco}
\end{table}

\subsection{Frequency ratios and the 3:2 radius}

\begin{figure}[htbp]
\centering
\includegraphics[width=0.85\textwidth]{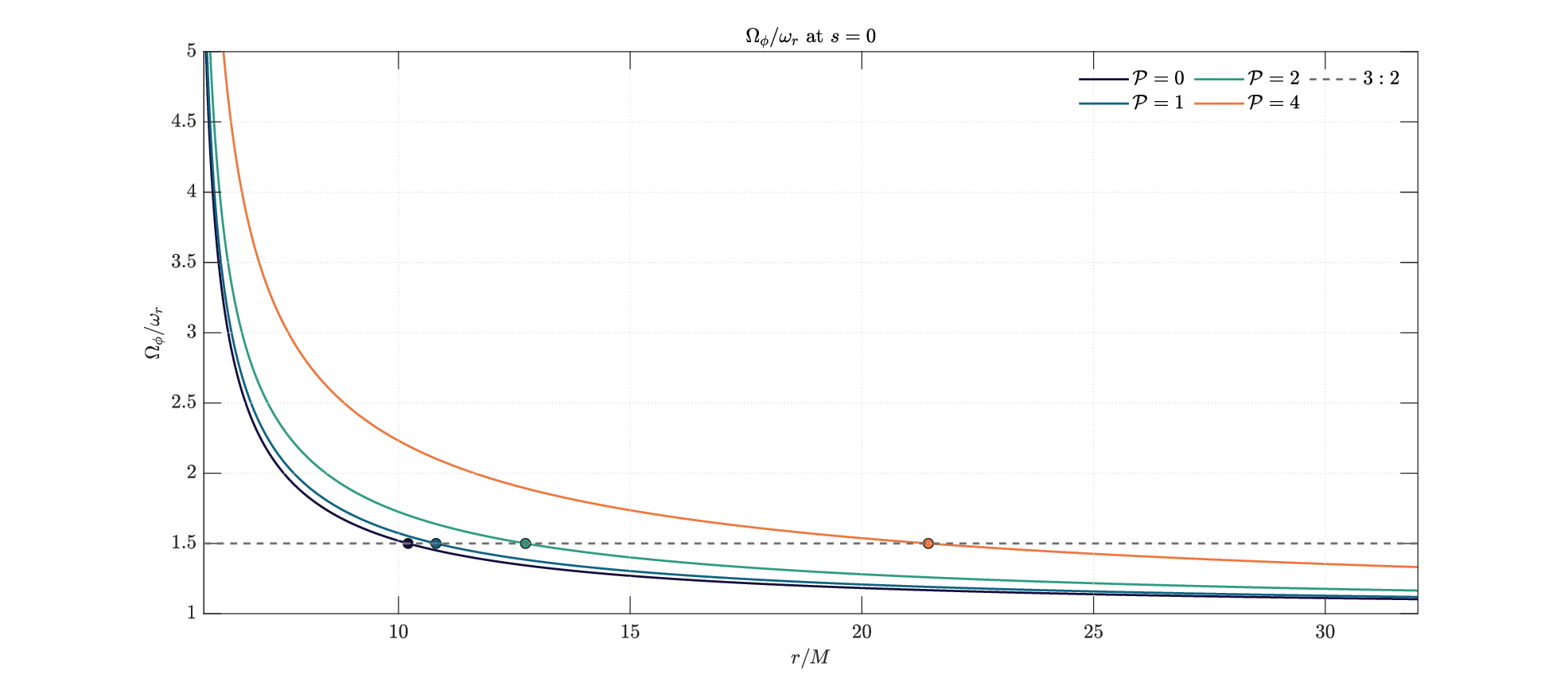}
\caption{Spinless frequency ratio $\Omega_\phi/\omega_r$ of circular cone orbits, Eq.~\eqref{eq:freq} at $s=0$, for magnetic RN with $P=0.5M$ and $\pc=0,1,2,4$, over $5.8M\le r\le32M$; the vertical range is cut at 5, so the rise towards the ISCO is not shown in full. The dashed line marks 3/2; the circles are the $s=0$ magnetic-RN radii of Table~\ref{tab:r32}.}
\label{fig:freq}
\end{figure}

This is a parameter study; no observed source is modelled. By \eqref{eq:freq} the radial epicyclic frequency follows the reduced radial dynamics, while $\Omega_\phi$ contains $1/\sin\vartheta_0$, so at fixed radius $\Omega_\phi/\omega_r$ grows with $\pc$ and the 3:2 radius moves outward (Fig.~\ref{fig:freq}). Table~\ref{tab:r32} gives the radii. For $s=0$ the $\pc$ dependence agrees with the spinless analysis of Ref.~\cite{OffEq25}; the spin correction at $s=0.1M$ is about $-0.26M$ at $\pc=0$ and $-0.63M$ at $\pc=4$.

\begin{table}[htbp]
\centering
\small
\begin{tabular}{lccccc}
\toprule
Background ($P=0.5M$) & $s/M$ & $\pc=0$ & $1$ & $2$ & $4$\\
\midrule
Magnetic RN & 0   & 10.2076 & 10.8106 & 12.7413 & 21.4345\\
            & 0.1 & 9.944   & 10.524  & 12.381  & 20.803\\[2pt]
Bardeen     & 0   & 10.3979 & 11.0095 & 12.9578 & 21.6667\\
            & 0.1 & 10.127  & 10.716  & 12.593  & 21.037\\
\bottomrule
\end{tabular}
\caption{Radius $r_{3:2}/M$ at which $\Omega_\phi/\omega_r=3/2$ for circular cone orbits ($g=2$). The $s=0.1M$ entries use the first-order $\cR''$, evaluated by complex-step differentiation of the analytic $\cR'$. The values depend on $\pc^2$ only.}
\label{tab:r32}
\end{table}

\subsection{Periodic orbits}

At fixed $\cJ=1.04\,\cJ_{\rm ISCO}=3.516\,\mu M$ (magnetic RN, $P=0.5M$, $s=0.1M$), Table~\ref{tab:periodic} lists the energies of four periodic orbits, obtained by solving $\tilde q(E)=w+v/z$ with \eqref{eq:dphi}. For $\pc\ge1$ the whole bound range has $\tilde q>1$, so the orbit $(1,1,0)$ does not exist. The remaining orbits move to lower energy as $\pc$ grows, by $0.4\times10^{-3}\mu$ to $1.5\times10^{-3}\mu$ between $\pc=0$ and $\pc=2$: at equal radial dynamics, the monopole changes which energies close.

\begin{table}[htbp]
\centering
\small
\begin{tabular}{ccccc}
\toprule
$\pc$ & $(1,1,0)$ & $(2,1,1)$ & $(3,1,2)$ & $(1,2,0)$\\
\midrule
0   & 0.946141 & 0.949628 & 0.949945 & 0.950228\\
0.5 & 0.945822 & 0.949563 & 0.949906 & 0.950214\\
1   & --       & 0.949345 & 0.949773 & 0.950164\\
2   & --       & 0.948091 & 0.948992 & 0.949853\\
\bottomrule
\end{tabular}
\caption{Energies $E/\mu$ of periodic cone orbits $(z,w,v)$ at $\cJ=3.516\,\mu M$ (magnetic RN, $P=0.5M$, $s=0.1M$, $g=2$). A dash means that the orbit does not exist at this $\cJ$.}
\label{tab:periodic}
\end{table}

%=====================================================================
\section{Conclusions}\label{sec:concl}
%=====================================================================

The radial projection \eqref{eq:nJ} is exact within the pole--dipole equations and holds for any static spherical metric: only the radial spin changes the opening of the Poincar\'e cone. At linear order in spin a circular cone orbit has a stationary spin axis. For $g=2$ it is the cone normal, and the radial dynamics is that of the equatorial aligned-spin problem with angular momentum $\cJ$; the radial potential, the ISCO and $\omega_r$ are independent of $qP$, while $\Omega_\phi$ and the azimuth per radial cycle carry the factor $1/\sin\vartheta_0$. For $g\ne2$ the axis is tilted, a hidden momentum appears, and the first-order circular-orbit energy and ISCO shift depend on $q$, $P$ and $g$ only through $\Lambda^2$. Integrations of the full equations reproduce these statements with residuals of order $s^2$, and the finite-spin relative equilibria confirm the ISCO coefficients within the pole--dipole model. They do not include the quadrupole and higher multipole structure of a generic extended body.

The scope is limited. The body is a pole--dipole test particle without self-force, radiation reaction or higher multipoles; the analytic results are first order in $s$, use the Tulczyjew condition (other SSCs describe the same body to dipole order \cite{CostaNatario15}) and the ansatz \eqref{eq:metric}; the finite-spin ISCO search covers magnetic RN with $P=0.5M$; and for Bardeen the probe couples minimally to the background field. The size of $\pc=(q/\mu)(P/M)$ also needs a remark. Since $P\le M$ in both examples, $\pc=O(1)$ requires $|q|/\mu\gtrsim1$, far above astrophysical bodies. For elementary particles the opposite holds: $q/\mu=2.0\times10^{21}$ for the electron, so $\pc=1$ needs only $P/M\approx5\times10^{-22}$, about $8\times10^{16}$ Dirac units ($qP=n\hbar/2$ \cite{Dirac31}) for a $10M_\odot$ black hole, against $2\times10^{38}$ for $P=M$. Such a charge leaves the metric practically Schwarzschild and puts an electron in the regime where the cone geometry and the frequency shifts apply, but its spin terms are then negligible ($s/M\approx10^{-17}$). We know of no system in which $\pc$ and $s/M$ are both appreciable; the spin results, in particular those for $g\ne2$, are therefore a study of the MPDS model in a range we treat as theoretical, and the 3:2 radii are not fits to observed sources.

Natural extensions are the epicyclic frequencies and periodic orbits for $g\ne2$, waveforms of eccentric and precessing cone orbits \cite{BravoGaete26}, rotating and dyonic black holes, and the quadratic-in-spin dynamics away from circular orbits, where resonances of the type found in Ref.~\cite{Zelenka20} may appear.

\paragraph{Author contributions}
Both authors contributed equally to conceptualisation, derivations, numerical work, figures, and writing and editing of the manuscript, and approved the final version.

\paragraph{Data and code availability}
No external observational data were used. The complete numerical source listings, Mathematica input, parameter definitions and numerical diagnostics are provided in the Supplementary Material; the Python calculations require only Python 3, NumPy, SciPy and mpmath.

\appendix
\renewcommand{\thesection}{\Alph{section}}
%=====================================================================
\section{Proof of the conservation law \texorpdfstring{\eqref{eq:Qxi}}{}}\label{app:proof}
%=====================================================================

Let $\xi$ satisfy $\nabla_{(\mu}\xi_{\nu)}=0$, $\mathcal L_\xi F=0$ and $\xi^\mu F_{\mu\nu}=-\partial_\nu\Phi_\xi$. Then
\begin{equation*}
\frac{\dd}{\dd\tau}\left(p_\mu\xi^\mu\right)=\xi_\mu\frac{Dp^\mu}{\dd\tau}+p^\mu u^\nu\nabla_\nu\xi_\mu,\qquad
\frac{\dd}{\dd\tau}\left(\tfrac12S^{\mu\nu}\nabla_\mu\xi_\nu\right)=\tfrac12\frac{DS^{\mu\nu}}{\dd\tau}\nabla_\mu\xi_\nu+\tfrac12S^{\mu\nu}u^\lambda\nabla_\lambda\nabla_\mu\xi_\nu .
\end{equation*}
(1) The term $p^{[\mu}u^{\nu]}$ of \eqref{eq:MPDS} contributes $p^\mu u^\nu\nabla_\mu\xi_\nu=-p^\mu u^\nu\nabla_\nu\xi_\mu$, which cancels the last term of the first relation. (2) With the Killing identity $\nabla_\lambda\nabla_\mu\xi_\nu=R_{\nu\mu\lambda\sigma}\xi^\sigma$, the second-derivative term cancels the spin--curvature contribution $-\frac12\xi_\mu R^\mu{}_{\nu\rho\sigma}u^\nu S^{\rho\sigma}$ by the pair symmetry of the Riemann tensor. (3) The Lorentz force gives $qu^\nu\xi^\mu F_{\mu\nu}=-q\,\dd\Phi_\xi/\dd\tau$. (4) The $\kappa$ terms give
\begin{equation*}
\frac\kappa2S^{\rho\sigma}\xi^\mu\nabla_\mu F_{\rho\sigma}+\kappa F^\mu{}_\rho S^{\rho\nu}\nabla_\mu\xi_\nu
=\frac\kappa2S^{\rho\sigma}\left(\xi^\mu\nabla_\mu F_{\rho\sigma}+2F_{\mu\sigma}\nabla_\rho\xi^\mu\right)
=\frac\kappa2S^{\rho\sigma}(\mathcal L_\xi F)_{\rho\sigma}=0 ,
\end{equation*}
using the antisymmetry of $S$ and of $\nabla\xi$. Hence $\dd Q_\xi/\dd\tau=0$, without a supplementary condition and without a spin expansion.

The rotations are $\xi_{(z)}=\partial_\phi$, $\xi_{(x)}=-\sin\phi\,\partial_\theta-\cot\theta\cos\phi\,\partial_\phi$ and $\xi_{(y)}=\cos\phi\,\partial_\theta-\cot\theta\sin\phi\,\partial_\phi$. One finds $\xi_{(x)}^\mu F_{\mu\nu}\dd x^\nu=\dd(P\sin\theta\cos\phi)$ and similarly for the others, so $\Phi_{(i)}=-Pn_i$. The spin parts follow from $\nabla_\mu\xi_\nu=\frac12(\dd\xi^\flat)_{\mu\nu}$; for $\xi_{(z)}$, $\xi^\flat=r^2\sin^2\theta\,\dd\phi$ and
\begin{equation*}
\tfrac12S^{\mu\nu}\nabla_\mu\xi_\nu=r\sin^2\theta\,S^{r\phi}+r^2\sin\theta\cos\theta\,S^{\theta\phi}=\cos\theta\,S^{\hat\theta\hat\phi}-\sqrt f\sin\theta\,S^{\hat\phi\hat r},
\end{equation*}
which is the $z$ component of \eqref{eq:J}.

%=====================================================================
\section{Numerical procedures}\label{app:num}
%=====================================================================

All quantities are dimensionless with $M=\mu=1$, and the metric functions are \eqref{eq:RN}--\eqref{eq:Bardeen}. The spinless ISCO is the largest exterior root of $rff''+3ff'-2rf'^2=0$, bracketed and refined with a safeguarded scalar solver; $\varepsilon_0^2=2f^2/(2f-rf')$ and $\ell_0^2=r^3f'/(2f-rf')$. The coefficient $-\varepsilon_1'(r_0)/\varepsilon_0''(r_0)$ is evaluated from the analytic $f$, $\varepsilon_0$ and $\varepsilon_1$, with arbitrary-precision arithmetic used to confirm the printed digits; the Schwarzschild limit $r_0=6$, $\varepsilon_0=\sqrt{8/9}$, $\ell_0=\sqrt{12}$, $\dd r_{\rm ISCO}/\dd s=-\sqrt{8/3}$ is recovered. The values $\Lambda_*$ are positive roots of the same coefficient with \eqref{eq:eps1gen}. For the 3:2 radii, $\varepsilon$ and $\ell$ take their circular values, $\omega_r$ follows from \eqref{eq:freq} with $\cR$ differentiated twice at fixed $\varepsilon,\ell$, and the outer root of $\Omega_\phi/\omega_r=3/2$ is accepted only outside the ISCO with both squared frequencies positive; the Schwarzschild value $r_{3:2}=10.8M$ is recovered. Turning-point integrals use $r(\chi)=\frac12(r_p+r_a)-\frac12(r_a-r_p)\cos\chi$, which removes the endpoint singularities, and periodic-orbit energies are bracketed within the bound range. The full-MPDS integrations and the relative-equilibrium solver are described in Sec.~\ref{sec:num}; all scripts and their output are in the SM.

%=====================================================================

\end{document}